# Considering the Contracted Schrödinger Equation for modeling the Probability Density Function. Application to the H and He atoms based on a mathematical methodology which involves the Laguerre functions.

J. E. Pérez *, D. G. Zaccari *, A. T. Soltermann **.

* Departamento de Física, Facultad de Ciencias Exactas Fco-Qcas y Naturales, Universidad Nacional de Río Cuarto, Río Cuarto, Argentina.
* * Departamento de Química, Facultad de Ciencias Exactas Fco-Qcas y Naturales, Universidad Nacional de Río Cuarto, Río Cuarto, Argentina.

## Abstract

The Contracted Schrödinger Equation depends on the exact wave function, probability density and the exact energy. For an atomic system composed of N electrons, solely with the Coulomb interaction between them and the fixed nucleus, we propose a model in which an *approximate reference wave function* is introduced into the terms that depend on the *exact wave function*. This results in a *new inhomogeneous second order partial differential equation* for a *new approximate probability density function* and a *corresponding new approximate energy*.

We design a robust algorithm to solve this differential equation by expanding a *particular solution* in terms of the *Laguerre functions*. The *expansion coefficients* are determined by solving an inhomogeneous matrix system, the *approximate energy* is obtained by means of the normalization condition, a first principle physical condition. This solution is shown step by step for the Hydrogen Atom, using the knowledge of its exact solution, to establish a general mathematical procedure.

We apply the method to the helium atom using a simple *approximate reference wave function.* The resulting *approximate probability density solution function* satisfies the cusp condition i.e. it is a general property of the solutions, giving an improvement with respect to the *approximate reference* one. The solution is non-negative with exponential decay at infinite. The obtained value of the *approximate energy* is interpreted through a relationship between the energy differences and densities differences, which is another property of the proposed model.

For the simple He reference wave function, we derive *an alternative* approximate differential equation by modeling a specific *component of the kinetic energy*, thereby transforming a *known term* in the original approximate differential equation, showing the corresponding results.

Because it is a rigorously founded, the model developed here for simple atomic systems can be extended to other quantum systems.

## 1. Introduction

For an N electron atom, considering only Coulomb interaction between them and each one with the fixed nucleus, the time independent Schrödinger equation, [1] page 256, in atomic units, is

$$\sum_{i=1}^{N}\left[-\frac{1}{2}\nabla_i^2\Psi\right]-Z\sum_{i=1}^{N}\left[\Psi/r_i\right]+\sum_{i=1}^{N-1}\sum_{j>i}^{N}\left[\Psi/r_{ij}\right]=E\Psi \tag{1}$$

Where, $\Psi=\Psi\left(\vec{r}_1,\sigma_1...\vec{r}_N,\sigma_N\right)$ is the *exact ground state wave function* that depends on the spatial and spin variables, i.e. $\left\{\vec{r}_i,\sigma_i\right\}$ respectively, $E$ corresponds to the exact ground state energy, $r_i=\left|\vec{r}_i\right|$ is the distance of the “*i”* electron to the fixed nucleus at the origin of coordinates and $r_{ij}=\left|\vec{r}_i-\vec{r}_j\right|$ is the inter-electron distance between electrons “*i*” and “*j*” respectively.

From equation (1) it can be deduced the following Contracted Wave Equation [2]

$$\frac{1}{4}\nabla_1^2\rho(\vec{r}_1)+Z\frac{\rho(\vec{r}_1)}{r_1}+E\,\rho(\vec{r}_1)=\sum_{\sigma_1...\sigma_N}\int d^3r_2...d^3r_N\left\{\frac{1}{2}\sum_{i=1}^{N}\left|\nabla_i\Psi\right|^2-\right.$$

$$\left.-Z\sum_{i=2}^{N}\frac{\left|\Psi\right|^2}{r_i}+\sum_{i=1}^{N-1}\sum_{j>i}^{N}\left[\frac{\left|\Psi\right|^2}{r_{ij}}\right]\right\} \tag{2}$$

Where $\rho(\vec{r}_1)$ is the probability density function, [1] page 363, given by

$$\rho(\vec{r}_1)=\sum_{\sigma_1...\sigma_N}\int d^3r_2...d^3r_N\left|\Psi\right|^2 \tag{3}$$

The equation (2) can be rewritten as

$$\frac{1}{4}\nabla_1^2\rho(\vec{r}_1)+Z\frac{\rho(\vec{r}_1)}{r_1}+E\,\rho(\vec{r}_1)=F\left[\Psi;\vec{r}_1\right] \tag{4}$$

The inhomogeneous function $f(\vec{r}_1)=F\left[\Psi;\vec{r}_1\right]$ in equation (4) corresponds to the right side of equation (2), it explicitly depends on $\Psi$ and $\vec{r}_1$ . The *form* of equation (4), suggests that if $\Psi$ is replaced by an *approximate reference wave function* $\Psi_{ar}$ into $F\left[\Psi;\vec{r}_1\right]$, i.e. generating the *known function* $f_{ar}(\vec{r}_1)=F\left[\Psi_{ar};\vec{r}_1\right]$ on the right, we get a *new* inhomogeneous partial differential equation given by

$$\frac{1}{4}\nabla^2\rho_s(\vec{r})+Z\frac{\rho_s(\vec{r})}{r}+E_s\,\rho_s(\vec{r})=f_{ar}(\vec{r}) \tag{5}$$

We must solve the equation (5) with a normalized $\rho_s(\vec{r})$ and then the following questions arise. Are the solutions $\rho_s(\vec{r})$ and $E_s$ close to the corresponding approximate references $\rho_{ar}(\vec{r})$ and $E_{ar}$ ? And what general properties, the solution satisfies, i.e. cusp condition, non negativity and exponential decaying?

These are the main subjects to consider in this exploratory work for H and He atomic systems, respectively.

## 2. Methodology

The methodology is presented in the following three subsections.

The **2.1** Subsection is about the way of solving equation (4) for the hydrogen atom, which for *N = 1 is an exact case;* this way of obtaining a particular solution provides a methodology applicable to the general case.

In the **2.2** Subsection, the *approach defined in the preceding subsection*, is applied to the He. Note that this case with *N = 2 corresponds to a genuine approximate one*, i.e. we don’t know the exact solution.

The **2.3** Subsection, shows that the equation (5) can be transformed into another one by changing the *kinetic energy term* on the left.

### 2.1. Exact case of Hydrogen

The equation (4) for N = 1, i.e. Hydrogen atom, is

$$\frac{\nabla^2 \rho_h}{4} + \frac{\rho_h}{r} + E_h \rho_h = \frac{\left|\nabla \Psi_h\right|^2}{2} \tag{6}$$

Introducing the normalized exact solution $\Psi_h = \frac{\exp(-r)}{(\pi)^{0.5}}$ for the ground state into the right side of equation (6), we must solve the following equation

$$\frac{\nabla^2 \rho_h}{4} + \frac{\rho_h}{r} + E_h \rho_h = \frac{\exp(-2\,r)}{2\,\pi} \tag{7}$$

We have the main aim of defining a methodology for solving the equation (7), i.e. to obtain $\rho_h$ and $E_h$, with the requirement that such a methodology can be applied to every atom. In this case, we know that it must be $\rho_h = \frac{\exp(-2r)}{(\pi)}$ and $E_h$ *= -0.5 a.u.*. This can be done by introducing a complete set of orthogonal functions. We consider a *particular solution* of the equation (7) which is obtained by introducing the following expansions

$$\rho_h(r) = \sum_{n=0}^{M} C_n \; u_n(r) \tag{8}$$

and

$$\frac{\exp(-2\,r)}{2\,\pi} = \sum_{n=0}^{M} \Gamma_n \; u_n(r) \tag{9}$$

where

$$\Gamma_n = \int_0^{\infty} dr \, \frac{\exp(-2\,r)}{2\,\pi} \, u_n(r) \tag{10}$$

with

$$u_n(r) = \exp\left(-\frac{r}{2}\right) L_n(r) \tag{11}$$

The functions $L_n(r)$ are the Laguerre polynomials of $n$ degree, [3] page 890. The functions given by equation (11) define a complete set of functions, i.e. Laguerre functions, [3] page 892; this complete set guarantees the proper convergence [4] of the expansions. The number $M$ defines the maximum value of $n$. Then the equation (7) in spherical coordinates, i.e. the natural choice, transforms into

$$\sum_{n=0}^{M} \left\{ \frac{u_n^{''}(r)}{4} + \frac{u_n^{'}(r)}{2r} + \frac{u_n(r)}{r} + E\, u_n(r) \right\} C_n = \sum_{n=0}^{M} \Gamma_n\, u_n(r) \tag{12}$$

In equation (12) a prima means derivative with respect to $r$, i.e. $u_n^{''}(r) = \frac{d^2\, u_n(r)}{d\, r^2}$.

We can obtain a matrix equation version of equation (12) by using that the Laguerre functions satisfy the following ortho-normalization condition:

$$\int_0^{\infty} dr\, u_n(r)\, u_m(r) = \delta_{n,m} \tag{13}$$

And for the sake of avoiding singularities, i.e. a possibility arising from the attraction Coulomb potential terms like $\frac{u_n(r)}{r}$, if we multiply by “$r\, u_n(r)$” and then integrating the equation (12), we get the following matrix equation

$$\sum_{n=0}^{M} D_{m,n}\, C_n = \sum_{n=0}^{M} R_{m,n}\, \Gamma_n \tag{14}$$

or analogously

$$\mathrm{D\,C} = \mathrm{R}\,\Gamma \tag{15}$$

where

$$R_{m,n} = \int\limits_0^{\infty} dr\, u_m(r)\, r\, u_n(r) \tag{16}$$

and

$$D_{m,n} = \frac{1}{4}\int\limits_0^{\infty} dr\, u_m(r)\, r\, u_n^{''}(r) + \frac{1}{2}\int\limits_0^{\infty} dr\, u_m(r)\, u_n^{'}(r) + \int\limits_0^{\infty} dr\, u_m(r)\, u_n(r) +$$

$$+ E_h \int\limits_0^{\infty} dr\, u_m(r)\, r\, u_n(r) \equiv$$

$$\equiv \frac{1}{4} S_{m,n} + \frac{1}{2} P_{m,n} + \delta_{m,n} + E_h \; R_{m,n} \tag{17}$$

All the matrices *S, P, R* and *Γ* have analytical elements and are evaluated in the Appendix.

We can obtain the coefficients $C_n$ from equation (15) by multiplying on the left using the inverse of the matrix “*D*”, this would give

$$\mathrm{C} = D^{-1} \; \mathrm{R} \; \Gamma \tag{18}$$

Given M, the corresponding “$D^{-1}$”matrix can be evaluated if we previously introduce a numerical value of “$E_h$” into *D*, this fact, i.e. that *C* depends on $E_h$, together with that the *probability density* must be normalized, generate a general procedure for obtaining a particular solution. In other words, for each M we must vary $E_h$ until the following function $Nor(E_h, M)$ defined as

$$Nor(E_h, M) = \int dV \; \rho_h(r) = 4 \, \pi \sum_{n=0}^{M} C_n \int_0^{\infty} dr \, r^2 \; u_n(r) \equiv 4\pi \sum_{n=0}^{M} C_n \; A_n \tag{19}$$

reaches the value “1”. This is justified from equation (6), because its integration over the whole space gives

$$E_h \int dV \rho_h = \frac{1}{2} \int dV \left| \nabla \Psi_h \right|^2 - \int dV \frac{\rho_h}{r} \tag{20}$$

It has been used that $\int dV \; \nabla^2 \rho_h = 0$ because the vector $\nabla \rho_h$ goes to the null vector at infinite. From equations (19) and (20) we see that *only for* “$E_h$ *such that* $Nor(E_h, M) = 1$*” one get the new energy that satisfies the equation.*

## 2.2. Application to the He

For the He atom, the equation (2) reads

$$\frac{1}{4} \nabla_1^2 \, \rho(\vec{r}_1) + 2 \frac{\rho(\vec{r}_1)}{r_1} + E \, \rho(\vec{r}_1) = \sum_{\sigma_1 \sigma_2} \int d^3 r_2 \left\{ \frac{1}{2} \sum_{i=1}^{2} \left| \nabla_i \Psi \right|^2 - \right.$$

$$\left. - 2 \frac{\left| \Psi \right|^2}{r_2} + \frac{\left| \Psi \right|^2}{r_{12}} \right\} \tag{21}$$

The *normalized approximate reference wave function*, named #1to be used as a first example in this work is

$$\Psi_{ar1} = \Psi_{ar1}(\vec{r}_1, \sigma_1, \vec{r}_2, \sigma_2) = \frac{\zeta^3}{\pi} \exp(-\zeta \, [r_1 + r_2]) \frac{1}{2^{0.5}} [\alpha(1)\beta(2) - \alpha(2)\beta(1)] \tag{22}$$

where $\zeta = 1.68$ is a fixed variational parameter and $\alpha(...)\ and\ \beta(...)$ correspond to spin up and down, respectively; the prefix “*ar1*” means “*approximate reference Wave Function, example # 1*”.

From equations (21) and (22) and using spherical coordinates i.e. the natural one, we obtain

$$\frac{1}{4}\nabla^2 \rho_{s1}(\vec{r}) + 2\frac{\rho_{s1}(\vec{r})}{r} + E_{s1}\,\rho_{s1}(\vec{r}) = \frac{\zeta^6}{\pi^2}\exp(-2\zeta\, r_1)\int_0^\infty dr_2\, r_2^2 \; .$$

$$.\left\{4\pi\zeta^2 \exp(-2\zeta\, r_2) - \frac{8\pi \exp(-2\zeta\, r_2)}{r_2} + 2\pi\int_0^\pi d\theta_2 \frac{\sin(\theta_2)\exp(-2\zeta\, r_2)}{|\vec{r}_1 - \vec{r}_2|}\right\} \tag{23}$$

When the integrals in equation (23) are evaluated, they give

$$\frac{1}{4}\nabla^2 \rho_{s1}(\vec{r}) + 2\frac{\rho_{s1}(\vec{r})}{r} + E_{s1}\,\rho_{s1}(\vec{r}) = \frac{\zeta^3}{\pi}\exp(-2\zeta\, r)\times$$

$$\times\left\{\zeta^2 - 2\zeta - \zeta\exp(-2\zeta\, r) + \frac{1-\exp(-2\zeta\, r)}{r}\right\} \tag{24}$$

In equation (24), the determination of $E_{s1}$ and $\rho_{s1}(\vec{r})$ is completely analogous to the procedure already defined for Hydrogen.

It is pertinent to note that integrating the equation (24), we obtain

$$E_{s1}\int dV \rho_{s1}(\vec{r}) = \int dV f_{ar1}(r) - 2\int dV \frac{\rho_{s1}(\vec{r})}{r} \tag{25}$$

In equation (25) which is the analogous of equation (20), if $E_{s1}$ is varied until $\int dV \rho_{s1}(\vec{r}) = 1$, the new approximate solution is obtained.

### 2.3 Modeling a kinetic energy term for generating another differential equation

Considering the ground state of the Hydrogen atom, for which the equations (6) and (7) hold, it follows that

$$\frac{\nabla^2 \rho_h}{4} + \frac{\rho_h}{r} + E_h\,\rho_h = \frac{\rho_h}{2} \tag{26}$$

Analogously, for the Helium atom, the equation (24) can be rearranged as follows

$$\frac{1}{4}\nabla^2 \rho_{s1} + 2\frac{\rho_{s1}}{r} + E_{s1}\,\rho_{s1} = \zeta^2\, \frac{\zeta^3}{\pi}\exp(-2\zeta\, r) + g_{ar1}(r)$$

$$= \zeta^2\, \rho_{ar1}(r) + g_{ar1}(r) \tag{27}$$

where

$$f_{ar1}(r) = \zeta^2 \rho_{ar1}(r) + g_{ar1}(r) \tag{28}$$

Observing in equations (26) and (27) the terms “$\rho_h / 2$” and “$\zeta^2 \rho_{ar1}$” respectively, both correspond to a part of the kinetic energy. Now, if we expect that in equation (27) “$\rho_{s1}$” and “$\rho_{ar1}$” are qualitatively similar, one can introduce the following *new* approximate differential equation for $\rho_s$ and $E_s$, named example #2,

$$\frac{1}{4}\nabla^2 \rho_{s2} + 2\frac{\rho_{s2}}{r} + E_{s2}\, \rho_{s2} - \zeta^2 \rho_{s2} = g_{ar1}(r) \tag{29}$$

In equation (29), we have introduced a model for a part of the “kinetic energy” in terms of $\rho_{s2}$, motivated from the H atom equation and the particular choice given by the equation (22), so that we expect to obtain an energy correction. And we also expect that the particular solution equation (29) has the qualitatively same behaviour of the corresponding to the equation (24).

## 3. Results

This section shows the numerical behavior of the proposed model. All the relevant properties must be characterized according to the reached convergence as M increases. However, observing and contrasting the equations (A1) and (A7) when $n$ is large, they go to zero as $\{0.6^n\}$ *and* $\{0.86^n n\}$, respectively. This behaviour, together with the fact that the components of the vector $A$ in equation (19) diverge as $n^2$, means for the He examples that one need much greater M than for the case of H. This can be avoided by introducing a scale factor $s$ into the Laguerre functions [5], i.e. instead of using the normalized $u(n,r)$, it is pertinent to use the scaled normalized set giving by $(s^{1/2}) u_n(s\,r)$. Proceeding with this criterion, the pertinent equations for the numerical treatment are

$$\rho_{h1}(r) = \sum_{n=0}^{M} C_n^{'} \left[ (s^{1/2}) u_n(s\,r) \right] \tag{30}$$

$$far(r) = \sum_{n=0}^{M} far_n \left[ (s^{1/2}) u_n(s\,r) \right] \tag{31}$$

$$\sum_{n=0}^{M} \left\{ \frac{r\, u_n^{''}(s\,r)}{4} + \frac{u_n^{'}(s\,r)}{2} + 2\, u_n(s\,r) + E_{s1}\, r\, u_n(s\,r) \right\} C_n^{'} = \sum_{n=0}^{M} far_n\, u_n(s\,r) \tag{32}$$

$$\sum_{n=0}^{M} \left\{ \frac{S_{mn}}{4} + \frac{P_{mn}}{2} + 2\, \frac{\delta_{mn}}{s} + E_{s1}\, \frac{R_{mn}}{s^2} \right\} C_n^{'} = \frac{far_m}{s} \tag{33}$$

$$far_n = \int_0^{\infty} dr\, r\, f_{ar}(r) \left[ (s^{1/2}) u_n(s\,r) \right] \tag{34}$$

The function $f_{ar}(r)$ corresponds to the function defined in equation (5), i.e. $f_{ar}(\vec{r})$.
For the case of He with the corrections defined in Section 2.3, now with the scaling, the new equations are the following

$$\sum_{n=0}^{M}\left\{\frac{S_{mn}}{4}+\frac{P_{mn}}{2}+2\frac{\delta_{mn}}{s}+\left[E_{s2}-\alpha^2\right]\frac{R_{mn}}{s^2}\right\}C_n^{'}=\frac{gar_m}{s} \tag{35}$$

$$gar_n=\int_0^{\infty}dr\; r\; g_{ar}(r)\left[\left(s^{1/2}\right)u_n(s\,r)\right] \tag{36}$$

The function $g_{ar}(r)$ corresponds to the function defined in equation (28).
The results for the H without scaling, and both cases for the He results, i.e. corresponding to the equations (33) and (35), respectively, are given in the Table, considering that $s = 3$.
Owing that the coefficients “***C***” given in equation (18), depend on $E$, the probability density of equation (8) must depends on $E$ too. Consequently, the normalization integral given in equation (19) has its own behavior, which is shown in Figure 1. By using standard numerical techniques or specific software, i.e. Mathematica, MathCAD, etc. one can obtain the energies shown in Table.

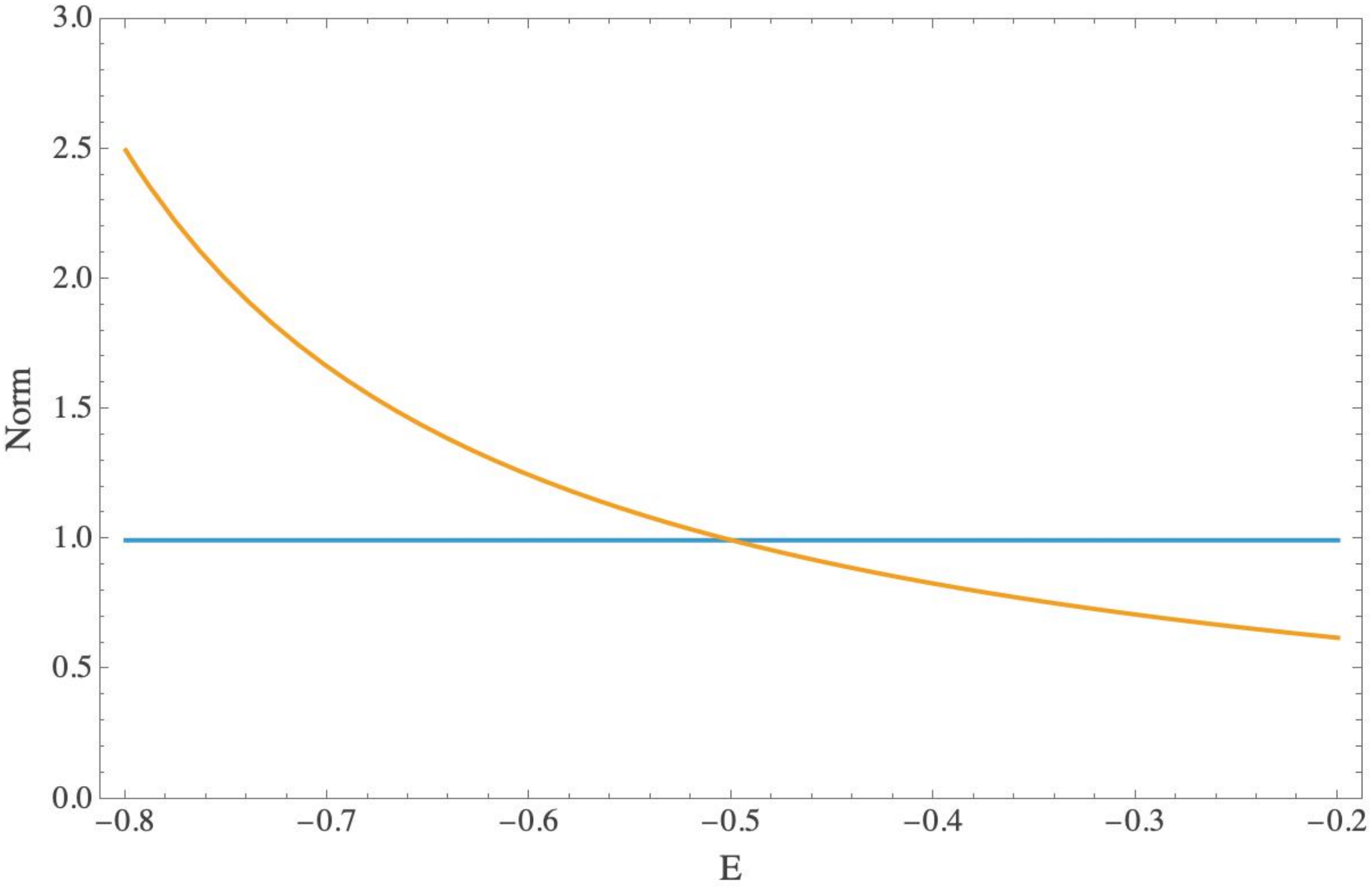

**Figure 1**
The function *Nor* vs. $E$ for the case H. All the values are in au.

For the cusp condition [6], in preliminary test calculation we considered the expansion $\ln(\rho) = a + b\,r + c\,r^2 + ...$ and saw that the coefficient $b = \rho'(0)/\rho(0)$ gave good results. However, the direct evaluation using the partial sums, i.e. $\sum_{n=0}^{M} C_n^{'}\left[u_n^{'}(0)\right] / \sum_{n=0}^{M} C_n^{'}\left[u_n(0)\right]$, gave the same behaviour, so that these last values were introduced into the Table.
The Bessel-Parseval partial sums, [7] page 23, are reported because they give a complimentary check of the convergence. The corresponding numbers in the Table are evaluated according to the following partial sums:

$$\sum_{n=0}^{M} \left(C_n^{'}\right)^2 \tag{39}$$

The nonnegative character and the exponential decaying are illustrated in Figure 2, where it is shown the behavior of $\ln(\rho_{s1})$ *vs.* $r$ in a broad interval of $r$.

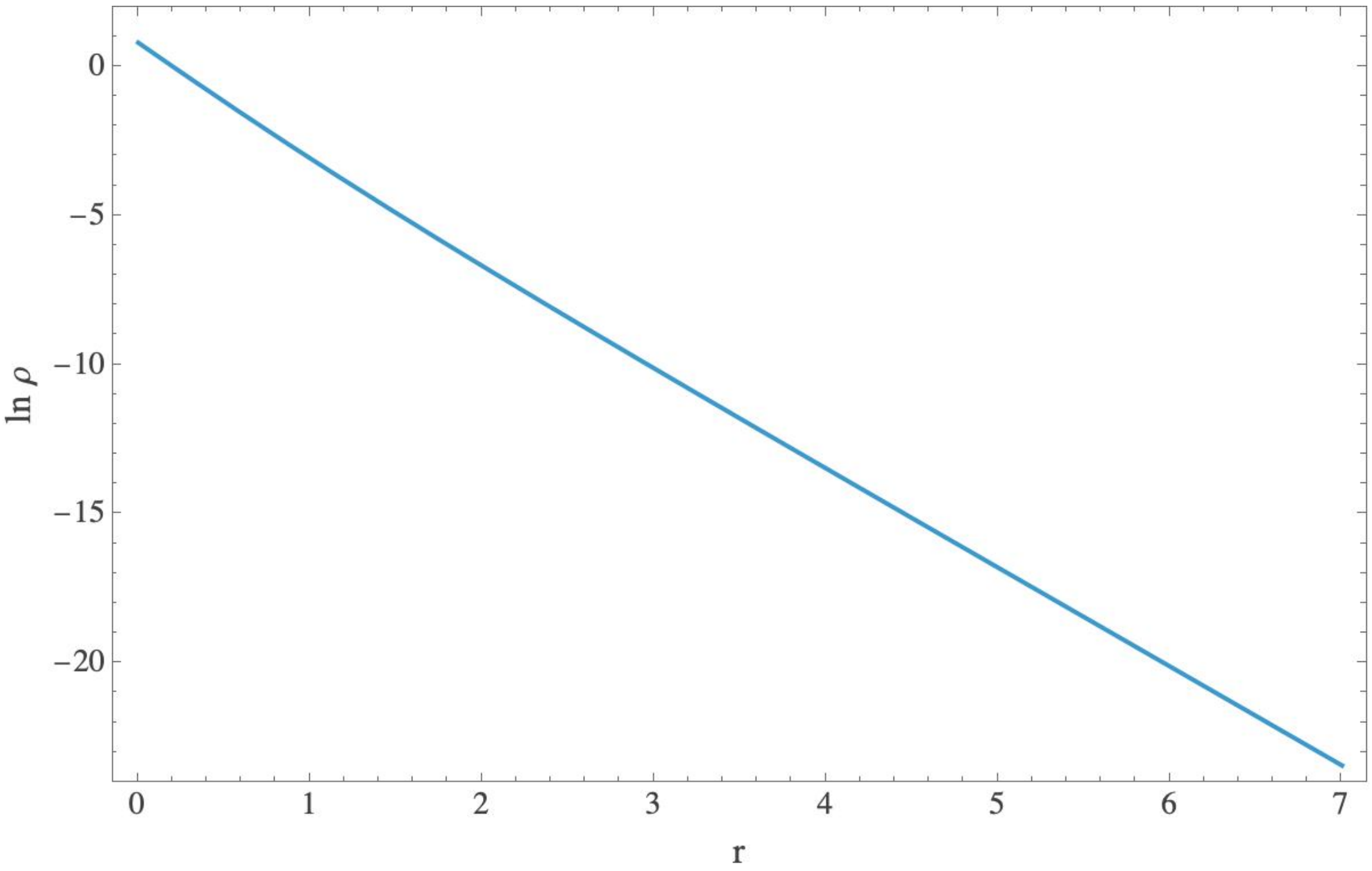

**Figure 2**
Graph of $\ln(\rho_{s1})$ *vs.* $r$ in a very broad interval. All the values are in au.

| | M | 20 | 40 | 60 | 80 | Ref. Value |
|---|---|---|---|---|---|---|
| Case | Property | | | | | |
| H | -Energy | 0.6134454 | 0.5000170 | 0.5000000 | | 0.5 |
| | -Cusp | 1.9994668 | 1.9999999 | 2.0000000 | | 2 |
| | Parseval | 0.0423811 | 0.0253320 | 0.0253303 | | 0.02533030 (**) |
| He (# 1) | -Energy | 3.2619380 | 3.2709617 | 3.2709691 | 3.2709691 | 2.90372 (*) |
| | -Cusp | 4.0030347 | 4.0000006 | 4.0000000 | | 4 |
| | Parseval | 0.7257395 | 0.6720197 | 0.6719916 | 0.6719916 | |
| He (# 2) | -Energy | 2.9518778 | 2.9919753 | 2.9919881 | 2.9919881 | 2.90372 (*) |
| | -Cusp | 4.0004094 | 4.0000002 | 4.0000000 | | 4 |
| | Parseval | 0.5070910 | 0.4843245 | 0.4843175 | 0.4843175 | |

**Table**
Energy: *Case He (# 1)*, is evaluated with equations (22), (24) and (33); *Case He (# 2)*, is evaluated with equations (22), (29) and (35). *Cusp*: the numbers correspond to the partial sums, given by $\sum_{n=0}^{M} C_n^{'}\left[u_n^{'}(0)\right] / \sum_{n=0}^{M} C_n^{'}\left[u_n(0)\right]$. *Parseval*: the numbers correspond to the partial sums, given in equation (39). The scaling parameter is 3. The case H is evaluated without scaling. (*) See reference [1]. (**) Exact value. All the values are in au.

## 4. Concluding remarks

This work shows that a particular solution to the inhomogeneous partial differential equation required by the model, i.e. a particular solution of equation (5) with $E_s$ as a negative parameter to be determined by the normalization condition, can be straightforwardly obtained, and this is achieved by introducing a complete set of functions. Which in our case the Laguerre functions, [3] page 890, are appropriate and this because they have basic properties that make them very useful for our purposes, i.e. it may give uniform convergence in any interval defined by $[c,\infty)$ with $c>0$, [7] page 361 and also these functions have exponential decaying at infinity.

From the general theory of Ordinary Differential Equations, [8] page 243, the particular solution sought must be a continue function, so that we will obtain uniform convergence in these expansions. However, uniform convergence doesn’t mean quick convergence, i.e. in our case the observed behaviour in the asymptotic zone where $r$ is large great cancellations of the $u(n,r)$ must occur because the particular solution is very small there. As is pointed out in the Results section, for He it is necessary to introduce a scaling factor [5]. This new procedure permits that with a parameter $M$ no greater than 60, the energy absolute error values be order $10^{-6}$ a.u., as it is documented by the Table varying $M$. The same can be asserted for the H case without such a scaling parameter, see Table. These results show that the proposed numerical algorithm is very pertinent.

The so large energy value obtained for the He example “#1” see Table indicates that our approximated reference wave function, given by equation (22) is far from the exact one. One can understand this result because the solution satisfies the cusp condition and also the following property. There is a relationship between the energy differences and the corresponding probability density differences that can be obtained from the differential equations involved. Considering the equation (2) and proceeding as in equation (25), rearranging terms, we can get

$$E_{s1} = \int dV f_{ar}(r) - 2\int dV \frac{\rho_{ar}(\vec{r})}{r} - 2\int dV \frac{\rho_{s1}(\vec{r})}{r} + 2\int dV \frac{\rho_{ar}(\vec{r})}{r} \tag{39}$$

$$E_{s1} - E_{ar} = -2\int dV \frac{\left[\rho_{s1}(\vec{r}) - \rho_{ar}(\vec{r})\right]}{r} \tag{40}$$

The equation (40) together with the relation between the changes in the differences of the resulting probability densities $\left[\rho_{s1}(\vec{r}) - \rho_{ar1}(\vec{r})\right]$ obtained for the example #1 considered in this work, give an explanation of the differences in the energies reported in the Table, i.e. $E_{s1} - E_{ar1} < 0$, because $\left[\rho_{s1}(\vec{r}) - \rho_{ar1}(\vec{r})\right]$ fundamentally is positive owing that the solution satisfies the cusp condition, and the approximate reference probability density do not.

The Table presented shows that the cusp condition is satisfied, even at low order of *M*. This is a property of this zone, i.e. effective uniform convergence in small intervals near $r=0$ with the proper behaviour of the solution. This must be true for all the cases, because multiplying by r the equation (5) and then taking the limit when r goes to zero, it results that $\rho_s{'}(0) = -2Z\rho_s(0)$.

The context defined by the H case and the particular exponential approximate reference wave function for the He example #1, just make it possible the introduction of another equation, i.e. equation (29), which comes from changing the kinetic term on the right, i.e. $\zeta^2 \rho_{ar}(r)$ by $\zeta^2 \rho_s(r)$, see Section 2.3. Consequently, the correction to the energy has the right sign, although with an unexpected good value, -2.99 au against -3.27 au, without lacking the quality of the other properties, see the Table. This result has not a universal character, it is proper of the exponentials used for the He example #1. With another approximate reference wave function, the model for the kinetic energy terms would not be the same. However, it is important to mention that the possibility of doing probe and error with different approximate reference wave functions is a tool that this model offers for searching the universality of the density functionals.

The asymptotic behavior of $\rho_{s1}(r)$ is exponential with the same exponent that $\rho_{ar1}(r)$. This is observed in the graphic, see Figure 3, and it is also corroborated with linear regressions, i.e. $\ln[\rho_{s1}] \cong \text{cte} - 2\alpha\ \text{r}$ in an appropriate interval. These results are suggesting the following trend. A care should be taken in the selection of the approximate reference wave function to be used, because it is known that the coefficient in the linear regression instead of being $-2\alpha$, it should be related to the first ionizing potential of the atom [9]. Here, it is also pertinent to mention that the lack of cusp condition for the approximate reference can worsen the energy result.

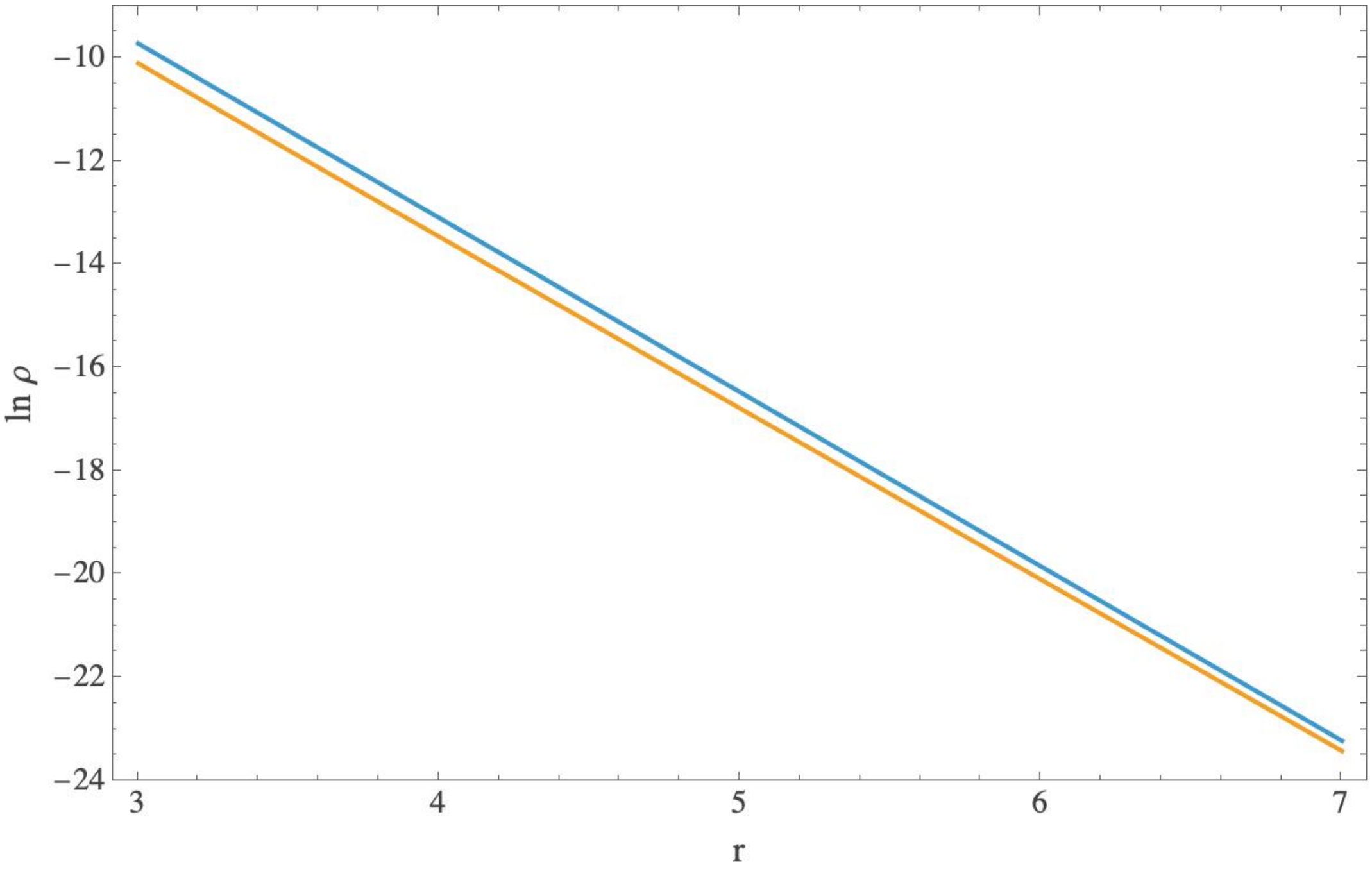

Figure 3
Graphs of the functions (orange graphic) $\ln[\rho_{s1}]$ and (blue graphic) $\ln[\rho_{ar1}]$ vs. $r$ respectively, for $r \ \varepsilon \ [3,7]$. All the values are in au.

In all the cases considered the solutions are *non negative functions*, i.e. there is no problem with the graphics of the functions $ln(\rho(r))$, see Figure 1. In other words, neither the convergence of the expansions nor a wrong behaviour of the approximate solution is evidenced here.

The model introduced in this work with, the founding equation (2) together with their corresponding approximate reference wave function and the obtained results constitute an approximate theoretically well founded method. It is in this respect one the main aim of this work, because it can be implemented to other quantum systems as a future work.

## Appendix

In this Appendix, the pertinent matrices needed in the numerical processes are given explicitly.

From equations (10) and (11) and using the properties of the Laguerre polynomials, see page 893 [3], the $\Gamma_n$ vector is

$$\Gamma_n = \int_0^{\infty} dr \, \frac{\exp(-2.5\, r)}{2\,\pi} \, Lag(n,r) = \frac{1}{2\pi} \, \frac{(2.5-1)^n}{(2.5)^{n+1}} \tag{A1}$$

From equation (16) and using the properties of the Laguerre polynomials, see page 890 [3], the symmetric matrix $R_{m,n}$ is

$$R_{m,n} = \int_0^\infty dr \; u_m(r)\, r\, u_n(r) = \int_0^\infty dr \exp(-r)\, Lag(n,r)\, r\, Lag(m,r) =$$

$$= \int_0^\infty dr \exp(-r) \frac{1}{2} \left\{ \left[ r\, Lag(n,r) \right] Lag(m,r) + Lag(n,r) \left[ r\, Lag(m,r) \right] \right\} =$$

$$= \int_0^\infty dr \exp(-r) \frac{1}{2} \left[ (2n+1)\, Lag(n,r) - n\, Lag(n-1,r) - (n+1)\, Lag(n+1,r) \right] Lag(m,r) +$$

$$+ \int_0^\infty dr \exp(-r) \frac{1}{2} \left[ (2m+1)\, Lag(m,r) - m\, Lag(m-1,r) - (m+1)\, Lag(m+1,r) \right] Lag(n,r) =$$

$$= \frac{1}{2} \left\{ \delta_{m,n}\, 2\,(m+n+1) - \left( m\delta_{(m-1),n} + n\delta_{(n-1),m} \right) - \left[ (m+1)\delta_{(m+1),n} + (n+1)\delta_{(n+1),m} \right] \right\} \qquad \text{(A2)}$$

From equation (17) and using the properties of the Laguerre polynomials, see [10], the $P_{m,n}$ matrix is

$$P_{m,n} = \int_0^\infty dr\, u_m(r)\, u_n'(r) = \int_0^\infty dr\, u_m(r) \left[ \frac{-\exp\left(\frac{-r}{2}\right)}{2} Lag(n,r) + \exp\left(\frac{-r}{2}\right) Lag'(n,r) \right] =$$

$$= \int_0^\infty dr\, u_m(r) \left[ \frac{-\exp\left(\frac{-r}{2}\right)}{2} Lag(n,r) - \exp\left(\frac{-r}{2}\right) \sum_{k=0}^{n-1} Lag(k,r) \right] =$$

$$= \left[ \frac{-\delta_{m,n}}{2} - \sum_{k=0}^{n-1} \delta_{m,k} \right] \qquad \text{(A3)}$$

From equation (17) and using the properties of the Laguerre functions, see page 892 [3], the $S_{m,n}$ matrix is

$$S_{m,n} = \int_0^\infty dr\, u_m(r)\, r\, u_n''(r) = \int_0^\infty dr\, u_m(r) \left\{ -u_n'(r) - \left[ -\frac{r}{4} + \frac{2n+1}{2} \right] u_n(r) \right\} =$$

$$= \int_0^\infty dr\, u_m(r) \left\{ -u_n'(r) - \left[ -\frac{r}{4} + \frac{2n+1}{2} \right] u_n(r) \right\} = -P_{m,n} + \frac{R_{m,n}}{4} - \frac{2n+1}{2} \delta_{m,n} \qquad \text{(A4)}$$

From the equation (19) using the properties of the Laguerre polynomials, see page 893 [3], the $A_n$ vector is

$$A_n = 4\pi \int_0^\infty dr r^2 u_n(n,r) = 4\pi \frac{\partial^2}{\partial \beta^2} \int_0^\infty dr \exp(-\beta r)\, Lag(n,r) \bigg|_{\beta=1/2} =$$

$$= 4\pi \frac{\partial^2}{\partial \beta^2} \frac{(\beta-1)^n}{(\beta)^{n+1}} \bigg|_{\beta=1/2} = 4\pi\, (-1)^n 8\left[(2n+1)^2 + 1\right] \qquad \text{(A5)}$$

The inhomogeneous term in equation (23) prior to the multiplication by “r”, generates the following vector

$$fap_n = \int_0^\infty dr\, r\, fap(r)\, u_n(r) = \frac{\zeta^3}{\pi} \int_0^\infty dr\, r \exp\left(-(2\zeta + 0.5)\, r\right) *$$

$$* \left\{ \zeta^2 - 2\zeta - \zeta \exp(-2\zeta\, r) + \frac{1 - \exp(-2\zeta\, r)}{r} \right\} Lag(n,r) \qquad \text{(A6)}$$

This vector is the analogous to the $\Gamma_n$ vector and it is evaluated following the same methodology to the $\Gamma_n$ vector, i.e. see the equation (A1), the $fap_n$ is

$$fap_n = -\frac{\zeta^3}{\pi} (\zeta^2 - 2\zeta)(2\zeta - 0.5)^{n-1} (2\zeta + 0.5)^{-(n+2)} (n - 2\zeta + 0.5) +$$

$$+ \frac{\zeta^3}{\pi} (2\zeta - 0.5)^n (2\zeta + 0.5)^{-(n+1)} - \frac{\zeta^3}{\pi} (4\zeta - 0.5)^n (4\zeta + 0.5)^{-(n+1)} +$$

$$+ \frac{\zeta^3}{\pi} \zeta (4\zeta - 0.5)^{n-1} (4\zeta + 0.5)^{-(n+2)} (n - 4\zeta + 0.5) \qquad \text{(A7)}$$

## Acknowledgements

Thanks are given to SECyT and UNRC PPI program for financial support and also to Chemistry and Physics Departments of “Facultad de Ciencias Exactas Físico Químicas y Naturales” of Rio Cuarto National University, Argentina.